\pdfoutput=1
\documentclass[letterpaper,twocolumn,10pt]{article}
\pdftrailerid{}
\usepackage[letterpaper,top=1in,bottom=1in,left=0.75in,right=0.75in,columnsep=0.33in]{geometry}
\usepackage{mathptmx}
\usepackage[T1]{fontenc}
\usepackage[utf8]{inputenc}
\usepackage[kerning,spacing]{microtype}
\usepackage{cite}
\usepackage{amsmath,amssymb}
\usepackage{graphicx}
\usepackage{booktabs}
\usepackage{xspace}
\usepackage{xurl}
\usepackage{xcolor}
\usepackage{enumitem}
\usepackage{tikz}
\usetikzlibrary{arrows.meta,positioning,calc}
\usepackage{hyperref}
\hypersetup{colorlinks, linkcolor={green!80!black}, citecolor={red!70!black}, urlcolor={blue!70!black},
  pdftitle={Pre-Q-Day Watch: A Daily Web Tracker for the Post-Quantum Transition After Early AI-Driven Cryptographic Warnings},
  pdfauthor={}, pdfcreator={}, pdfproducer={}, pdfsubject={}, pdfkeywords={}}
\usepackage[capitalise,nameinlink]{cleveref}
\newcommand{\sysname}{Pre-Q-Day Watch\xspace}
\newcommand{\preqday}{Pre-Q-Day\xspace}
\newcommand{\rih}[1]{\smallskip\noindent\textbf{#1}}
\newcommand{\trackerurl}{\url{https://spies-at-tamu.github.io/pre-q-day-watch}}
\definecolor{affected}{RGB}{190,40,30}

\newcommand{\AffectedN}{3{,}307\xspace}%
\newcommand{\AffectedPct}{25.2\%\xspace}%
\newcommand{\AnsweredN}{13{,}116\xspace}%
\newcommand{\ChainOnlyN}{16\xspace}%
\newcommand{\ClassicalPct}{32.3\%\xspace}%
\newcommand{\EduAffectedPct}{19.3\%\xspace}%
\newcommand{\EduAnsweredN}{2{,}954\xspace}%
\newcommand{\EduClassicalPct}{44.2\%\xspace}%
\newcommand{\EduPqPct}{55.8\%\xspace}%
\newcommand{\ExpBeforeN}{3{,}267\xspace}%
\newcommand{\GovAffectedPct}{20.6\%\xspace}%
\newcommand{\GovAnsweredN}{2{,}140\xspace}%
\newcommand{\GovClassicalPct}{36.3\%\xspace}%
\newcommand{\GovPqPct}{63.7\%\xspace}%
\newcommand{\LeafOnlyN}{1{,}838\xspace}%
\newcommand{\MovedOffN}{29\xspace}%
\newcommand{\MovedOntoN}{29\xspace}%
\newcommand{\NameGainPts}{10\xspace}%
\newcommand{\NetDropN}{4\xspace}%
\newcommand{\NoticeDays}{102\xspace}%
\newcommand{\PaceDropN}{236\xspace}%
\newcommand{\PanelEdu}{3{,}053\xspace}%
\newcommand{\PanelGov}{2{,}292\xspace}%
\newcommand{\PanelSites}{15{,}103\xspace}%
\newcommand{\PqPct}{67.7\%\xspace}%
\newcommand{\ScanDay}{14 December\xspace}%
\newcommand{\ScannerLines}{2{,}400\xspace}%
\newcommand{\StartAffectedN}{3{,}311\xspace}%
\newcommand{\StartDay}{7 December\xspace}%
\newcommand{\TopAffectedPct}{28.2\%\xspace}%
\newcommand{\TopAnsweredN}{8{,}259\xspace}%
\newcommand{\TopClassicalPct}{27.0\%\xspace}%
\newcommand{\TopKAffectedN}{173\xspace}%
\newcommand{\TopKAnsweredN}{770\xspace}%
\newcommand{\TopKGradeAN}{312\xspace}%
\newcommand{\TopKGradeBN}{270\xspace}%
\newcommand{\TopKGradeCN}{152\xspace}%
\newcommand{\TopKGradeDN}{36\xspace}%
\newcommand{\TopKNoAnswerN}{230\xspace}%
\newcommand{\TopPqPct}{73.0\%\xspace}%
\newcommand{\TopTenAffectedN}{5\xspace}%
\newcommand{\TrackDays}{7\xspace}%
\newcommand{\ValChromeChainAgree}{198\xspace}%
\newcommand{\ValChromeKexAgree}{197\xspace}%
\newcommand{\ValChromeN}{198\xspace}%
\newcommand{\ValSampleN}{200\xspace}%
\newcommand{\ValTwoNetPct}{99.8\%\xspace}%
\newcommand{\ValWireAgree}{195\xspace}%
\newcommand{\ValWireN}{195\xspace}%

\begin{document}
\date{}
\title{\Large \bf Pre-Q-Day Watch: A Daily Web Tracker for the Post-Quantum Transition After Early AI-Driven Cryptographic Warnings}
\author{
{\rm Mengxiao Wang \quad Nitesh Saxena}\\
Texas A\&M University\\
\texttt{\{jacksonwang, nsaxena\}@tamu.edu}
}
\maketitle

\begin{abstract}
Websites protect their visitors with two uses of classical public-key cryptography (e.g., RSA or discrete-logarithm-based schemes). For confidentiality, a key exchange feeds into the symmetric-key encryption that hides the traffic, and for authentication, certificate authority (CA) signatures establish the server's identity. An attacker can record this traffic today and, if equipped with a powerful quantum computer in the future, will decrypt it later, and an attacker who breaks one CA key that browsers trust can impersonate any website. After reports of AI-assisted advances in cryptanalysis, the U.S. National Security Agency (NSA) urged an immediate move to post-quantum cryptography. We call this day \preqday, a precursor to Q-Day, when quantum computers break classical cryptography. Chrome, Edge and Safari then decided to distrust every chain with a CA key on the P-256 curve from 15 March 2027. However, public post-quantum trackers and measurement studies follow only the key exchange, and on-demand checkers test one site at a time, so no public source counts how many websites are on such chains. In this paper, we present \sysname, the first academic web tracker of both exposures. Unlike other trackers, it builds each chain as a browser does, examines every CA key on it, and tests the same \PanelSites websites daily. This brief reports its design, implementation and validation against headless Chrome, and a preliminary analysis of its data from \StartDay to \ScanDay. By then, \ClassicalPct of reachable sites still used a classical key exchange, and \AffectedN sites, including www.google.com, were still on such chains, a number that fell by only \NetDropN in the first week. Site owners, CAs and browser vendors can now follow both exposures.

\end{abstract}

\section{Introduction}
\label{sec:intro}

Every website relies on classical public-key cryptography, such as RSA or discrete-logarithm schemes, for confidentiality and authentication. The key exchange of Transport Layer Security (TLS) gives each connection a fresh symmetric key for encrypting the traffic, and a chain of certificate authority (CA) signatures proves the server's identity. One attacker stores encrypted traffic now and reads it on Q-Day, when quantum computers break this cryptography, and another breaks a CA key and forges certificates for any website. After reports of AI-assisted advances in cryptanalysis, the U.S. National Security Agency (NSA) urged an immediate move to post-quantum cryptography on 2 December 2026, a day we call \preqday (precursor to Q-Day)~\cite{oncd2026statement,nsa2026pqc}. Chrome, Edge and Safari then decided to distrust every certificate chain with a CA key on the P-256 curve from 15 March 2027~\cite{chrome2026p256,msedge2026p256,applerootprogram2026}. Sites on such chains will show a full-page warning.

\begin{figure*}[t]
\centering
\begin{tikzpicture}[font=\footnotesize, >={Latex[length=1.6mm]},
  num/.style={font=\footnotesize\bfseries, inner sep=0.5pt},
  lab/.style={inner sep=1pt, align=center},
  cert/.style={draw, line width=0.5pt, align=center, inner sep=2pt, minimum height=10mm},
  server/.pic={\draw[line width=0.5pt] (0,0) rectangle (8mm,7mm);
    \foreach \y in {1.75,3.5,5.25} \draw[line width=0.5pt] (1.5mm,\y mm) -- (6.5mm,\y mm);},
  doc/.pic={\draw[line width=0.5pt] (0,0) -- (0,8mm) -- (4.5mm,8mm) -- (6.5mm,6mm) -- (6.5mm,0) -- cycle;
    \draw[line width=0.5pt] (4.5mm,8mm) -- (4.5mm,6mm) -- (6.5mm,6mm);
    \foreach \y in {1.6,3.2,4.8} \draw[line width=0.5pt] (1.2mm,\y mm) -- (5.3mm,\y mm);},
  terminal/.pic={\draw[line width=0.5pt] (0,0) rectangle (14mm,10mm);
    \draw[line width=0.5pt] (0,8mm) -- (14mm,8mm);
    \node[font=\footnotesize\ttfamily\bfseries, inner sep=0pt] at (4.5mm,4mm) {>\_};},
  calendar/.pic={\draw[line width=0.5pt] (0,0) rectangle (10mm,9mm);
    \draw[line width=0.5pt] (0,6.5mm) -- (10mm,6.5mm);
    \foreach \x in {2.5,7.5} \draw[line width=0.8pt] (\x mm,8mm) -- (\x mm,10mm);
    \foreach \x in {1.5,4,6.5} \foreach \y in {1.2,3.6} \draw[line width=0.4pt] (\x mm,\y mm) rectangle ++(2mm,1.6mm);},
  window/.pic={\draw[line width=0.5pt] (0,0) rectangle (13mm,10mm);
    \draw[line width=0.5pt] (0,8.2mm) -- (13mm,8.2mm);
    \foreach \i in {1,2,3} \fill (\i*1.1mm,9.1mm) circle (0.35mm);
    \fill[black!45] (2.5mm,1.5mm) rectangle (4.5mm,6mm);
    \fill[black!45] (5.5mm,1.5mm) rectangle (7.5mm,4.5mm);
    \fill[affected] (8.5mm,1.5mm) rectangle (10.5mm,3.5mm);},
  person/.pic={\draw[line width=0.5pt] (0,3.5mm) circle (1.5mm);
    \draw[line width=0.5pt] (-2.6mm,0) arc (180:0:2.6mm) -- cycle;}]

\pic at (8mm,-11mm) {doc};
\node[lab, anchor=north] at (11.25mm,-11.5mm) {Tranco list\\ \PanelSites sites};
\draw[->] (16.5mm,-7mm) -- node[num, above=3pt] {1} (44mm,-7mm);
\pic at (45mm,-12mm) {terminal};
\node[lab, anchor=north] at (52mm,-12.5mm) {Scanner};
\draw[->] (60.5mm,-4.5mm) -- node[lab, above=1pt] {ClientHello: X25519MLKEM768 + X25519} (122.5mm,-4.5mm);
\draw[->] (122.5mm,-9.5mm) -- node[lab, below=1pt] {ServerHello: chosen group, certificates} (60.5mm,-9.5mm);
\node[num] at (64.5mm,-7mm) {2};
\pic at (124mm,-11mm) {server};
\pic at (134mm,-11mm) {server};
\pic at (144mm,-11mm) {server};
\node[lab, anchor=north] at (138mm,-11.5mm) {Websites (bare, www)};
\pic at (164mm,-11mm) {server};
\node[lab, anchor=north] at (168mm,-11.5mm) {CA server\\ (AIA)};

\pic at (3mm,-33.5mm) {doc};
\node[lab, anchor=north] at (6.25mm,-34mm) {Mozilla\\ roots};
\node[cert, minimum width=18mm] (root) at (24mm,-29.5mm) {Root CA};
\node[cert, minimum width=26mm, draw=affected, dashed, line width=0.7pt] (inter) at (55mm,-29.5mm) {Intermediate CA\\ \textcolor{affected}{P-256 key}};
\node[cert, minimum width=26mm] (leaf) at (91mm,-29.5mm) {Site certificate\\ own key: any type};
\draw[->] (10mm,-29.5mm) -- (root.west);
\draw[->] (root.east) -- node[lab, above=1pt] {signs} (inter.west);
\draw[->] (inter.east) -- node[lab, above=1pt] {signs} (leaf.west);
\node[lab, text=affected, anchor=north] at (inter.south) {affected: browsers distrust};
\draw[->] (52mm,-16.5mm) -- node[num, left=3pt] {3} (inter.north -| 52mm,0);
\draw[->] (168mm,-18.5mm) |- (61mm,-20.5mm) -- (inter.north -| 61mm,0);
\node[lab, anchor=south] at (110mm,-20.5mm) {missing intermediate};
\pic at (113mm,-34mm) {calendar};
\node[lab, anchor=north] at (118mm,-35mm) {Daily record};
\pic at (136mm,-34.5mm) {window};
\node[lab, anchor=north] at (142.5mm,-35mm) {Public page};
\pic at (169mm,-33mm) {person};
\node[lab, anchor=north] at (169mm,-34mm) {Readers};
\draw[->] (leaf.east) -- node[num, above=3pt] {4} (112.5mm,-29.5mm);
\draw[->] (123.5mm,-29.5mm) -- node[num, above=3pt] {5} (135.5mm,-29.5mm);
\draw[->] (149.5mm,-29.5mm) -- node[num, above=3pt] {6} (165.5mm,-29.5mm);
\end{tikzpicture}
\caption{Data collection of \sysname. Each day, the scanner takes the fixed list of sites (1) and makes a TLS handshake with both names of each site, offering the key shares that Chrome offers. The group that the server chooses tells whether the key exchange is hybrid or classical (2). From the certificates that the server sends, the scanner rebuilds the chain that a browser verifies, fetches a missing intermediate from the address in its Authority Information Access (AIA) field, and ends at a root in the Mozilla store. A P-256 key on a CA certificate marks the site as affected (3). Each result is compared with the previous day (4) and published on the next day (5, 6).}
\label{fig:overview}
\end{figure*}
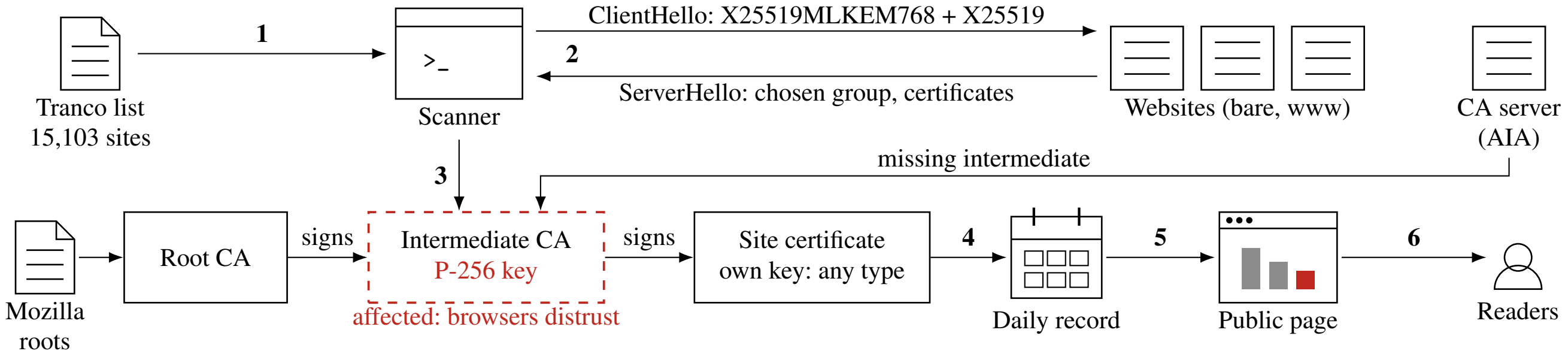

However, the public sources on the post-quantum migration show only the exposure to the first attacker. Cloudflare Radar reports the share of requests to Cloudflare with a post-quantum key exchange~\cite{cloudflare2026radarpq}, API Tracker tests the API hosts of popular sites every day~\cite{apitracker2026pq}, and PostQuantumSecurity.org tests the largest banks every month~\cite{pqs2026banks}. Measurement studies scanned up to one million domains~\cite{wickramasinghe2026mindthegap,f52026pqc,cryptagion2026mlkem}, and on-demand checkers test the key exchange of one site at a time~\cite{digicertpqcchecker,wizpqctester,testomatopqchecker}. None of them examines the CA keys above a site's certificate. The sources that do examine CA keys do not show the state of live sites. Analyses of Certificate Transparency (CT) logs count the certificates that P-256 CAs issued~\cite{ctlogs2026p256,csa2026p256}, not the sites that serve them today, and a checker of certificate chains tests one domain on request and keeps no record~\cite{opencryptography2026}. As a result, no public source shows how many websites the P-256 rule affects today or whether that number is falling.

The two exposures can differ on the same site. For example, on \ScanDay, www.google.com, www.cloudflare.com and openai.com all negotiated the hybrid post-quantum key exchange, so a tracker of the key exchange counts them as migrated. However, each of the three served a certificate signed by an intermediate CA with a P-256 key, and each would show the warning in Chrome if nothing changed before the deadline. In this paper, we present \sysname, the first academic web tracker that measures both exposures for \PanelSites websites daily and publishes them on a public page\footnote{\trackerurl} (Figure~\ref{fig:overview}). Unlike the trackers above, \sysname examines every CA key on the chain that a browser builds. Unlike CT analyses and on-request checks, it observes the same live sites each day, so a change at a site is visible the next day.

This brief reports the design, implementation and validation of \sysname (\S\ref{sec:design}, \S\ref{sec:impl}) and a preliminary analysis of its data from \StartDay to \ScanDay (\S\ref{sec:results}). Each day, \sysname makes one TLS handshake with the bare domain of each site and one with its www name, which different machines often serve. Because a server can send extra certificates or omit an intermediate, \sysname then builds the chain as a browser does. It downloads a missing intermediate through the Authority Information Access (AIA) field, stops at a root in the Mozilla root store, and marks a site as affected if this chain is valid and contains a P-256 CA key. We validated these results against packet captures and against headless Chrome, and we repeat the comparison with Chrome weekly (\S\ref{sec:impl}). On \ScanDay, \ClassicalPct of reachable sites still selected a classical key exchange, and \AffectedN sites (\AffectedPct) chained to a P-256 CA key (\S\ref{sec:results}).

The tracker turns these measurements into information that defenders can act on. A site owner can look up any site, see which CA key triggers the rule, and read the steps to replace the certificate. An affected site needs only a new certificate from a chain without a P-256 CA key, and it can keep its own key. CAs and content delivery networks (CDNs) can see how many of the sites that they serve remain affected, and browser vendors, journalists and policy makers can quote a dated count that changes every day. To keep the record comparable over time, the list of sites is fixed, every change of the method has a version and a date, and results from different versions are never drawn as one line. \sysname will run through the deadline and afterwards, so the same record will show how many sites displayed the warning and how fast they recovered. We make three contributions:
\begin{itemize}[leftmargin=*,topsep=2pt,itemsep=1pt]
\item \textbf{A Public Tracker of Both Exposures.} We present \sysname, which measures the key exchange and every CA key in the certificate chain of the same \PanelSites websites each day, under both their bare and www names, and publishes the results the next day (\S\ref{sec:design}, \S\ref{sec:impl}). To our knowledge, it is the first public tracker that follows the CA keys of live sites daily, while the other trackers follow the key exchange only (\S\ref{sec:related}).
\item \textbf{A Scanner Validated Against Chrome.} We build a scanner that offers the key exchange groups and cipher suites of Chrome and builds each chain as a browser does. On a random sample of \ValSampleN sites, our scanner agrees with headless Chrome on the P-256 result for all \ValChromeN sites that Chrome reached and on the key exchange for \ValChromeKexAgree of them, and we repeat this comparison every week (\S\ref{sec:impl}).
\item \textbf{A Public Daily Record Before the Deadline.} We publish the result of every scan with a lookup, a feed of changes and a countdown chart, so that anyone can follow each site. On \ScanDay, the page showed \AffectedN affected sites (\AffectedPct), and in the first week this number fell by only \NetDropN, against about \PaceDropN at an even pace (\S\ref{sec:results}).
\end{itemize}

\section{Background}
\label{sec:background}

\begin{figure}[t]
\centering
\begin{tikzpicture}[font=\footnotesize, >={Latex[length=1.6mm]},
  atk/.style={draw=affected, dashed, line width=0.7pt, ->},
  txt/.style={align=left, inner sep=0pt, anchor=north west},
  person/.pic={\draw[line width=0.5pt] (0,3.5mm) circle (1.5mm);
    \draw[line width=0.5pt] (-2.6mm,0) arc (180:0:2.6mm) -- cycle;},
  window/.pic={\draw[line width=0.5pt] (0,0) rectangle (13mm,9mm);
    \draw[line width=0.5pt] (0,7.4mm) -- (13mm,7.4mm);
    \foreach \i in {1,2,3} \fill (\i*1.1mm,8.2mm) circle (0.35mm);},
  server/.pic={\draw[line width=0.5pt] (0,0) rectangle (11mm,10mm);
    \foreach \y in {2.5,5,7.5} \draw[line width=0.5pt] (2mm,\y mm) -- (9mm,\y mm);}]
\pic at (0,0) {window};
\node[anchor=south] at (6.5mm,9.6mm) {Visitor};
\pic at (73mm,-0.5mm) {server};
\node[anchor=south] at (78.5mm,9.6mm) {Website};
\draw[<->, line width=0.6pt] (13.6mm,4.5mm) -- (72.4mm,4.5mm) node[pos=0.62, above=0.5pt] {TLS connection};
\pic at (24mm,15mm) {person};
\draw[atk] (24mm,4.9mm) -- (24mm,14.4mm) node[pos=0.45, left=0.5pt, text=affected] {copies};
\node[txt, text width=53mm] at (29.5mm,23mm) {\textbf{Recorder.} Stores the encrypted traffic today and decrypts it once a quantum computer breaks the key exchange. A hybrid key exchange stops this attack.};
\node[draw=affected, dashed, line width=0.7pt, align=center, inner sep=2pt] (ca) at (73mm,-15mm) {Intermediate CA\\ \textcolor{affected}{P-256 key}};
\draw[->, line width=0.5pt] (ca.north) -- (75.5mm,-0.9mm) node[pos=0.5, left=0.5pt] {signs};
\pic at (44mm,-19mm) {person};
\draw[atk] (ca.west) -- (47.6mm,-16.4mm) node[midway, above=0.5pt, text=affected] {breaks};
\draw[atk] (41.2mm,-15.2mm) -- (10mm,-0.9mm) node[midway, sloped, below=0.5pt, text=affected] {forged certificate};
\node[txt, text width=84mm] at (0mm,-24mm) {\textbf{Forger.} Breaks one CA key that browsers trust and presents a forged certificate for any website to its visitors.};
\pic at (0,-45mm) {window};
\draw[affected, line width=0.7pt] (3.2mm,-44.2mm) -- (9.8mm,-44.2mm) -- (6.5mm,-38.6mm) -- cycle;
\node[text=affected, inner sep=0pt, font=\scriptsize\bfseries] at (6.5mm,-42.2mm) {!};
\node[txt, text width=68mm] at (16mm,-35mm) {\textbf{From 15 March 2027.} Chrome, Edge and Safari distrust every chain with a P-256 CA key. A site still on such a chain shows its visitors a full-page warning.};
\end{tikzpicture}
\caption{The two attackers that \sysname measures exposure to. Dashed red arrows are attack steps. A site with a classical key exchange is exposed to the recorder, and a site whose certificate chain contains a P-256 CA key loses the browsers' trust on 15 March 2027.}
\label{fig:threat}
\end{figure}
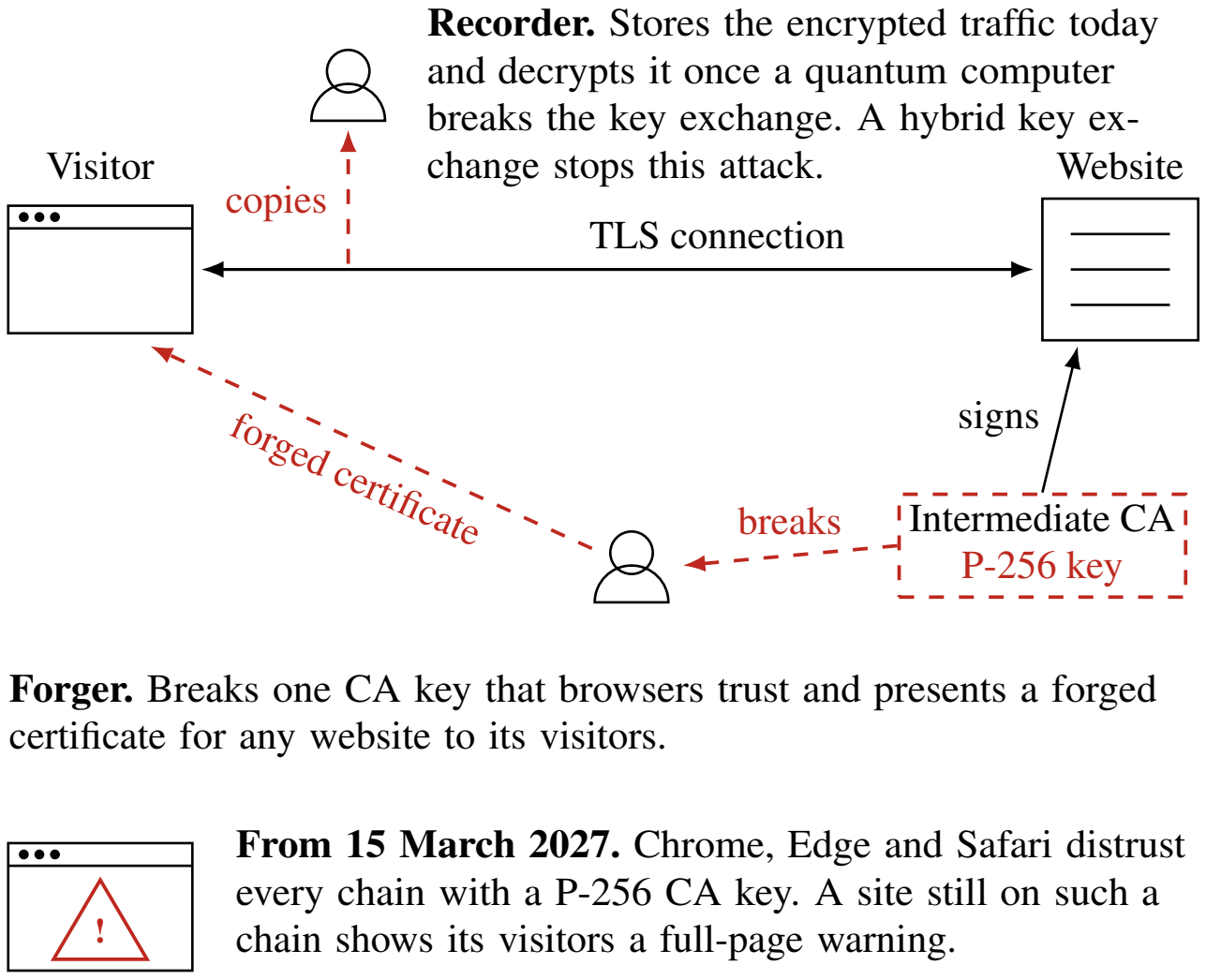

\rih{Two Attackers on a TLS Connection.} A TLS connection relies on public-key cryptography twice, and each use has its own attacker (Figure~\ref{fig:threat}). Both uses rest on factoring (RSA) or on the discrete logarithm (X25519 and ECDSA), which Shor's algorithm solves on a large quantum computer~\cite{shor1997}. For confidentiality, the key exchange produces the session key for the symmetric-key encryption of the traffic. A passive attacker can store the encrypted traffic of a connection today and decrypt it years later, once a powerful quantum computer breaks the key exchange. This attack is known as harvest now, decrypt later. The hybrid group X25519MLKEM768 defends against it by running the classical X25519 exchange together with ML-KEM, the lattice-based key encapsulation mechanism that NIST standardized, so the session key stays secret unless both are broken. A server gains this protection with an update of its TLS library and keeps its certificate.

The second use is authentication. The server proves possession of the private key that matches its certificate, that certificate carries the signature of an intermediate CA, and the intermediate carries the signature of a root CA in the browser's trust store. An active attacker who recovers the private key of one of these CAs can issue a certificate for any domain, because browsers accept every trusted CA for every site. A site's identity therefore depends on all CA keys that browsers trust, and not only on the keys of the CA that the site chose. A site also cannot remove this exposure alone, since the intermediate and root keys belong to the CAs, and a browser can only accept or reject them.

\rih{Pre-Q-Day.} In the week of 30 November, several announcements made the second attacker an urgent concern (Table~\ref{tab:timeline}). Anthropic published results on lattice problems that an unreleased model had found~\cite{anthropic2026lattices}, and the Cryptography Incident Review Group concluded that the main result is too slow to threaten ML-KEM~\cite{cirg2026lattice}. Two days later, a joint statement of United States agencies addressed what new AI models can do in cryptanalysis, the NSA advised an immediate transition for national security systems, and nine technology companies supported this guidance~\cite{oncd2026statement,nsa2026pqc,industry2026statement}. Q-Day, the day on which a quantum computer breaks classical public-key cryptography, may still be years away. We call 2 December \preqday, a precursor to Q-Day, because on that day the threat became a concern of the whole Web. Our tracker, \sysname, takes its name from this day and began its daily scans three days later.

\rih{The P-256 Rule.} On 3 December, one day after \preqday, Google announced the rule that this paper calls the \emph{P-256 rule}. From 15 March 2027, Chrome will reject a server certificate if any CA certificate on its chain has a key for the Elliptic Curve Digital Signature Algorithm (ECDSA) on the P-256 curve~\cite{chrome2026p256}, and Edge and Safari will do the same~\cite{msedge2026p256,applerootprogram2026}. The rule covers CA keys only. Neither a P-256 key in the site's own certificate nor the key exchange triggers it.

This scope follows from the forger's reach. A forger who breaks a site's own key can impersonate only that site, while a forger who breaks a CA key can sign a certificate for every site on the Web. The rule removes these CA keys from the trust of the browsers for all sites at once, at the cost that every site still on such a chain fails in the browser on that day. On the day of Google's announcement, Google Trust Services said that it would pause ECDSA issuance until it has intermediates with larger keys and would revoke its P-256 intermediates within 90 days~\cite{gts2026defaults}. Let's Encrypt already signs its ECDSA certificates with P-384 intermediates, and it plans to issue post-quantum Merkle Tree Certificates from February 2027~\cite{le2026algorithms}.

\begin{table}[t]
\centering
\small
\caption{Events of late 2026 that led to the P-256 rule, with the days on which \sysname began scanning and the rule begins to apply.}
\label{tab:timeline}
\begin{tabular}{@{}lp{0.72\columnwidth}@{}}
\toprule
Date & Event \\
\midrule
30 Nov & Anthropic publishes papers on lattice cryptography~\cite{anthropic2026lattices}; a review group assesses them~\cite{cirg2026lattice} \\
2 Dec & \preqday: joint government statement, NSA guidance and an industry statement call for faster migration~\cite{oncd2026statement,nsa2026pqc,industry2026statement} \\
3 Dec & Google announces the P-256 rule for Chrome~\cite{chrome2026p256}; Google Trust Services pauses ECDSA issuance~\cite{gts2026defaults} \\
5 Dec & \sysname starts its daily scans \\
15 Mar 2027 & Chrome, Edge and Safari begin to reject chains with a P-256 CA key \\
\bottomrule
\end{tabular}
\end{table}

\section{Design of the Tracker}
\label{sec:design}

For each site on each day, \sysname records the two properties that decide the site's migration status. These are the key exchange that a Chrome user would negotiate and the keys on the certificate chain that Chrome would verify. Three goals shaped the design. First, each result must match what a browser decides, because browsers enforce the P-256 rule. Second, results from different days must be comparable, so that a change in a count reflects a change at a site. Third, the scan must place almost no load on the sites. Figure~\ref{fig:overview} shows how the tracker obtains its data, and this section explains the decisions behind each step.

\rih{Site List.} We took the Tranco list of 4 December~\cite{tranco} and kept two groups of domains. The first group is the 10,000 most popular domains, which receive a large part of all visits. The second group is every domain under .edu (\PanelEdu) and under .gov or .mil (\PanelGov) among the one million most popular domains. Universities and government agencies often run their own servers, and government agencies were among the parties that the joint statement of December addressed. After removing duplicates, the daily list has \PanelSites sites, and it never changes. Once a week, the tracker also scans the 100,000 most popular domains, and it scanned all one million domains once at the start. Sites that visitors ask us to follow are scanned every day as a separate list and do not enter any count in this paper.

\rih{Handshake.} For each site, the scanner makes one TLS handshake with the bare domain and one with the www name, because different machines often serve the two names. Each handshake offers Chrome's key exchange groups in Chrome's order, with key shares for X25519MLKEM768 and for X25519, and Chrome's list of TLS 1.2 cipher suites, so the server makes the choice that it would make for a Chrome user. If a handshake fails, the scanner retries with classical groups only and, if this succeeds, once more as Chrome. This order separates a server that fails on the post-quantum offer from a server that was unreachable for a moment. The scanner also requests the home page once to learn which of the two names serves the content, and it requests nothing else. A site counts as protected against recording if the server selects X25519MLKEM768 on the name that serves the site's content.

\rih{Certificate Chain.} The certificates that a server sends are not always the chain that a browser verifies, because a server can send extra certificates or omit an intermediate. The scanner therefore builds the chain as a browser does. Starting from the site's certificate, it finds the certificate whose key verifies the signature, downloads a missing intermediate from the address in the Authority Information Access (AIA) field, and stops at a root in the Mozilla root store. A site is \emph{affected} by the P-256 rule if this chain is valid on the day of the scan and at least one CA certificate on it has a P-256 key, under either of the two names. A site whose certificate already fails in browsers does not count as affected. This definition follows the rule and ignores the site's own key. On \ScanDay, \LeafOnlyN sites had a P-256 key only in their own certificate and will remain trusted, while \ChainOnlyN sites had another type of key and were affected because of a CA above them.

\begin{table}[t]
\centering
\small
\caption{Grades that \sysname assigns to a site. The P-256 column marks a P-256 key in the site's certificate or in a CA certificate of its chain, so it covers more sites than the P-256 rule, which ignores the site's own key.}
\label{tab:grades}
\begin{tabular}{@{}llll@{}}
\toprule
Grade & Key exchange & P-256 & Exposure \\
\midrule
A & hybrid & no & neither \\
B & hybrid & yes & impersonation if P-256 breaks \\
C & classical & no & recorded traffic decrypted later \\
D & classical & yes & both \\
\bottomrule
\end{tabular}
\end{table}

\rih{Grades.} To summarize both exposures in one symbol, the tracker gives each site one of four grades (Table~\ref{tab:grades}). The grade combines the key exchange with the presence of any P-256 key, in the site's own certificate or in a CA certificate. It is therefore broader than the P-256 rule, since a site with grade B or D keeps the browsers' trust if its only P-256 key is its own. The page shows the grade of each of the 1,000 most popular sites in a grid and marks the affected sites separately.

\rih{Daily Record.} After each scan, the tracker compares every site with the previous day and lists the sites that left a P-256 chain, switched to one, or changed their key exchange. Only sites that answered on both days are compared. This record per site distinguishes a tracker from a series of surveys. Two surveys with the same total can hide many sites that changed in opposite directions, and a change can be reversed at the next renewal, for example if a CDN alternates between two certificates that it holds for a site. The scanner also records the IP address that answered and assigns it to a CDN, a large cloud provider or another network, so that the page can report who serves each group of sites.

\section{Implementation and Validation}
\label{sec:impl}

\rih{Scanner and Schedule.} The scanner is a Python program of about \ScannerLines lines. It runs the OpenSSL command-line client for each handshake, which gives it control over the offered groups and cipher suites, and it needs OpenSSL 3.5 or later because earlier releases lack ML-KEM. Certificates are parsed with the Python \texttt{cryptography} library, and a pool of worker threads processes the list. In the normal case, each name receives one handshake per day. The daily scan runs as a scheduled job on a virtual machine in a commercial cloud in the United States, and a second machine on a different network repeats the scan every day. On 6 December, the two networks agreed on \ValTwoNetPct of the sites. A weekly job scans the larger list, and all connections use IPv4.

\rih{Publication.} Each day's results appear on the public page on the following day. The page is a static site, and a build step writes the counts, the tables and a preview image into the HTML itself. Search engines, link previews and readers without JavaScript therefore see the numbers of the day. The page shows the latest scan and the last two weeks. It contains the number of affected sites next to a countdown to the deadline, one row of counts per list, the daily trend, the grades of the 1,000 most popular sites, and the sites that changed since the previous scan. A table ranks the CA certificates with a P-256 key by the number of affected sites and names the CDN that serves them. The page also offers one sentence with the numbers of the day that journalists can quote. The method, its versions and its limits are described on the same page.

\rih{Lookup and Subscriptions.} A visitor can search the daily list and see the key exchange, the certificate key, the CA keys and the grade of a site. For a site outside the list, a small web service runs the same handshake on request, and the result has a link that can be shared. Readers can follow the tracker in three ways. Daily changes are published as an Atom feed, a summary appears every Monday in a public repository whose releases readers can receive by email, and a calendar file holds the key dates. A site owner can also ask the tracker to follow a hostname through a public form. The tracker then checks the hostname at once, replies with the result, and scans it every day. Finally, other websites can embed a countdown widget that shows the days left and the number of affected sites.

\rih{Method Versions.} Comparing our first scans with independent tools led to two changes of the method in the first three days, and each version has a number and a date. Version 1.0, on 5 December, judged the chain from the certificates that the server sent and scanned one name per site. Version 1.1, on 6 December, builds the verified chain of Section~\ref{sec:design}, retries a failed handshake before it records a classical key exchange, and counts only chains that are valid on that day. Version 1.2, on 7 December, scans both names of every site. This last change raised the measured share of the hybrid key exchange by about \NameGainPts percentage points, because the name that serves a site's content is often a different server from its bare domain. The trend charts on the page therefore start again on 7 December, and this paper reports the first week under version 1.2.

\begin{table}[t]
\centering
\small
\caption{Agreement of the scanner with independent tools on a random sample of \ValSampleN sites, and between the two networks that run the daily scan.}
\label{tab:validation}
\begin{tabular}{@{}llr@{}}
\toprule
Record & Compared with & Agreement \\
\midrule
Key exchange & Wireshark capture & \ValWireAgree{} / \ValWireN \\
Key exchange & headless Chrome & \ValChromeKexAgree{} / \ValChromeN \\
P-256 CA key on chain & headless Chrome & \ValChromeChainAgree{} / \ValChromeN \\
Result per site & second network & \ValTwoNetPct of sites \\
\bottomrule
\end{tabular}
\end{table}

\rih{Validation.} We validated the scanner against two independent tools on \ValSampleN sites drawn at random from the daily list (Table~\ref{tab:validation}). First, we captured the scanner's handshakes with Wireshark and read the selected group from the packets. The captures cover \ValWireN handshakes, and they agree with the scanner's record on all of them. Second, we loaded each site in headless Chrome and read, through the Chrome DevTools Protocol, the key exchange group of the connection and the certificate chain that Chrome built for the site. Because Chrome builds this chain independently of our code, the comparison also checks the scanner's chain building.

Chrome reached \ValChromeN of the sites, and its key exchange matches the scanner's record for \ValChromeKexAgree of them. The one remaining site alternates between two servers. Chrome's result for the P-256 CA key matches the scanner's record for all \ValChromeN sites. We repeat the comparison with Chrome every week on a new random sample, so that a change in Chrome or in the scanner that alters many results appears within a week.

\section{Views of the Public Page}
\label{sec:results}

The public page presents each scan in three views, a table of counts per list, the grades of the most popular sites and a chart of the countdown to 15 March. This section shows the three views for the scan of \ScanDay, the last day of the first week under the current method, so that a reader can see what the tracker reports and how to read it. The page itself replaces these numbers every day. Every share is a share of the sites that answered on that day, and each site counts once, whatever its traffic. On \ScanDay, \AnsweredN of the \PanelSites sites answered.

\begin{table}[t]
\centering
\small
\caption{Scan of \ScanDay by list. Affected sites chain to a P-256 CA key and lose the browsers' trust on 15 March 2027 unless their chain changes.}
\label{tab:latest}
\begin{tabular}{@{}lrrrr@{}}
\toprule
 & & \multicolumn{2}{c}{Key exchange} & \\
\cmidrule(lr){3-4}
List & Answered & Hybrid & Classical & Affected \\
\midrule
All sites & \AnsweredN & \PqPct & \ClassicalPct & \AffectedPct \\
Tranco top 10,000 & \TopAnsweredN & \TopPqPct & \TopClassicalPct & \TopAffectedPct \\
.edu & \EduAnsweredN & \EduPqPct & \EduClassicalPct & \EduAffectedPct \\
.gov and .mil & \GovAnsweredN & \GovPqPct & \GovClassicalPct & \GovAffectedPct \\
\bottomrule
\end{tabular}
\end{table}

\rih{Counts per List.} Table~\ref{tab:latest} gives the two exposures for the whole list and for each of its three parts. On \ScanDay, \ClassicalPct of the sites that answered selected a classical key exchange, so their traffic can be recorded today and decrypted later. No site in the list served a post-quantum certificate, so the identity of every site still rests on classical signatures. In addition, \AffectedN sites (\AffectedPct) chained to a P-256 CA key and will show a full-page warning in Chrome, Edge and Safari from 15 March unless their chain changes before then. The two exposures often fall on different sites. For example, www.google.com and www.cloudflare.com have grade B, because they negotiate the hybrid key exchange and chain to a P-256 intermediate. A tracker of the key exchange alone would therefore count them as done.

\begin{figure}[t]
\centering
\includegraphics[width=\columnwidth]{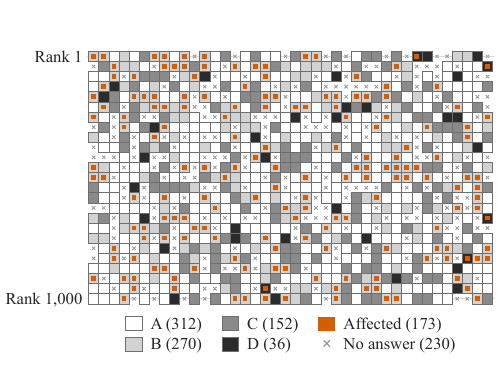}
\caption{Grades of the 1,000 most popular sites on \ScanDay, one cell per site in rank order (Table~\ref{tab:grades} defines the grades). A red mark shows an affected site.}
\label{fig:grades}
\end{figure}

\rih{Grades of the Most Popular Sites.} Figure~\ref{fig:grades} shows the grid in which the page displays the 1,000 most popular sites, one cell per site in rank order. The grid lets a visitor see at a glance how far the most visited part of the Web has come and where the affected sites are. Because each site keeps its cell from one day to the next, a visitor who returns on a later day can see which of the popular sites changed. Of the \TopKAnsweredN sites that answered on \ScanDay, \TopKGradeAN have grade A, \TopKGradeBN grade B, \TopKGradeCN grade C and \TopKGradeDN grade D. The red marks show the \TopKAffectedN affected sites, which are spread over all ranks, and \TopTenAffectedN of them are among the ten most popular domains, including www.google.com and www.youtube.com. The other \TopKNoAnswerN domains did not answer under either name, often because they carry infrastructure and serve no website, as akamai.net does.

\begin{figure}[t]
\centering
\includegraphics[width=\columnwidth]{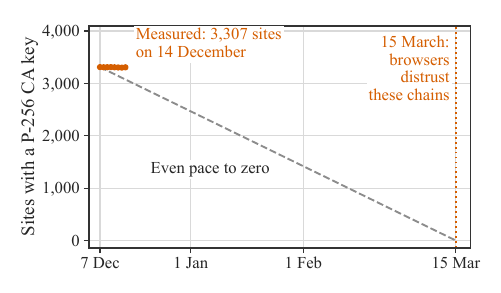}
\caption{The countdown chart of the public page after the first week. Red points are the daily counts of sites that chain to a P-256 CA key, and the dashed line falls to zero on 15 March 2027 at an even pace.}
\label{fig:countdown}
\end{figure}

\rih{Progress Toward the Deadline.} The countdown chart compares the daily count of affected sites with an even pace toward zero on the deadline (Figure~\ref{fig:countdown}). Points above the line mean that the sites behind the count are behind that pace. In the first week, the count went from \StartAffectedN on \StartDay to \AffectedN on \ScanDay, a net drop of \NetDropN, while the even pace would have removed about \PaceDropN sites. The daily record explains the small net change. Among the sites that answered on both days, \MovedOffN left a P-256 chain and \MovedOntoN others switched to one, so the total hid \MovedOffN changes in each direction. The count can still fall quickly, because \ExpBeforeN of the \AffectedN affected sites hold a certificate that expires before 15 March, and the chart will show on the next day whether their new chains avoid P-256 CA keys.

\section{Related Work}
\label{sec:related}

\begin{table*}[t]
\centering
\small
\caption{Public sources on the post-quantum migration of the Web. Only \sysname observes the CA keys of the same live sites every day.}
\label{tab:trackers}
\begin{tabular}{@{}lllcc@{}}
\toprule
Source & What it observes & Repeats & Key exchange & CA keys \\
\midrule
Cloudflare Radar~\cite{cloudflare2026radarpq} & share of the requests through one CDN & continuously & \checkmark & -- \\
API Tracker~\cite{apitracker2026pq} & API hosts of 1,000 popular sites & daily & \checkmark & -- \\
PostQuantumSecurity.org~\cite{pqs2026banks} & home and login pages of 100 banks & monthly & \checkmark & -- \\
F5 Labs~\cite{f52026pqc} & one million domains & yearly & \checkmark & -- \\
CRYPTAGION~\cite{cryptagion2026mlkem} & 380 websites of European organizations & once & \checkmark & -- \\
Mind the Gap~\cite{wickramasinghe2026mindthegap} & one million domains & three rounds & \checkmark & -- \\
PQSee~\cite{sowa2024pqc,ncsa2026pqsee} & traffic of one organization's network & continuously & \checkmark & -- \\
Key exchange checkers~\cite{digicertpqcchecker,wizpqctester,testomatopqchecker} & one site that a user enters & on request & \checkmark & -- \\
CT analyses~\cite{ctlogs2026p256,csa2026p256} & certificates logged in one month & once & -- & of issued certificates \\
Open Cryptography~\cite{opencryptography2026} & chains of one domain that a user enters & on request & -- & \checkmark \\
\midrule
\sysname & both names of \PanelSites fixed sites & daily & \checkmark & \checkmark \\
\bottomrule
\end{tabular}
\end{table*}

\rih{Public Trackers of the Key Exchange.} Table~\ref{tab:trackers} compares \sysname with the public sources on this migration. Three trackers repeat their measurement of the key exchange. Cloudflare Radar reports the share of the requests through one CDN with a post-quantum key exchange, so it counts requests and not sites~\cite{cloudflare2026radarpq}. API Tracker tests the API hosts of 1,000 popular sites every day~\cite{apitracker2026pq}, and PostQuantumSecurity.org tests the home page and the login page of the 100 largest banks once a month~\cite{pqs2026banks}. None of the three inspects the certificate chain, so they show the exposure to recording but not the exposure to forged certificates. For the networks of single organizations, PQSee analyzes the traffic that crosses a network and reports the algorithms that its connections use~\cite{sowa2024pqc,ncsa2026pqsee}. It therefore shows an organization what its own users and servers negotiate, while \sysname shows what public websites offer to every browser.

\rih{On-Demand Checkers.} Several tools test one site at the moment a user asks. The checkers of DigiCert, Wiz and testomato test the key exchange of a domain that a user enters, and testomato also displays the key of the site's certificate~\cite{digicertpqcchecker,wizpqctester,testomatopqchecker}. The source closest to the second exposure that we track is Open Cryptography, which lists the public CA certificates with a P-256 key and checks the certificate chains of a domain that a user enters~\cite{opencryptography2026}. Such a check answers for one domain at the time of the request, so it yields neither a count of affected sites nor a history. In contrast, \sysname tests the same \PanelSites sites every day and keeps the result of each day, which yields the number of affected sites and the list of sites that changed. Its lookup offers the same check on request for any other site.

\rih{Measurements of Post-Quantum Deployment.} Several studies have measured the key exchange at a larger scale than any tracker. Mind the Gap scanned one million domains in three rounds until March 2026 and found that the share of domains with the hybrid key exchange as default grew from 31\% to 49\%~\cite{wickramasinghe2026mindthegap}. F5 Labs reported that 54\% of the top one million sites supported a post-quantum key exchange in 2026, and only 22\% of the sites outside Cloudflare~\cite{f52026pqc}. CRYPTAGION tested 380 websites of European organizations and found no post-quantum certificate among them~\cite{cryptagion2026mlkem}, and smaller studies cover organizations in the United Kingdom~\cite{loizou2026uk} and a sample of domains~\cite{dubey2026readiness}. These studies end with their last scan, and none of them records the keys of the CAs on a site's chain.

\rih{Analyses of Issued Certificates.} Analyses of CT logs do examine CA keys. One analysis found that P-256 CAs signed 27.5\% of the certificates issued in November 2026~\cite{ctlogs2026p256}, and the Cloud Security Alliance mapped which parts of the Web's public key infrastructure depend on these CAs~\cite{csa2026p256}. However, a logged certificate may be unused or already replaced, and one certificate may serve many sites, so a share of issued certificates is not a share of websites. These analyses also describe one month and are not repeated. \sysname complements them, because it observes the certificates that live sites serve on each day. Its share of affected sites, \AffectedPct on \ScanDay, is therefore a different quantity from the share of issued certificates, and it can change from one day to the next without any change in issuance.

\rih{Tracking Responses to Cryptographic Events.} Earlier studies followed how servers responded to a cryptographic failure. After the Heartbleed disclosure, Durumeric et al.\ scanned the Internet repeatedly and showed how fast servers patched~\cite{durumeric2014heartbleed}, and Zhang et al.\ found that few sites reissued and revoked their certificates~\cite{zhang2014reissue}. Heninger et al.\ found weak keys that poor randomness had produced~\cite{heninger2012psqs}, and Yao et al.\ tested whether servers send certificate chains that clients can validate~\cite{yao2025chaos}. In these events, the failure became public without warning, so the measurement could start only afterwards. The P-256 rule differs, because the browsers announced it \NoticeDays days before it takes effect. A tracker that started with the announcement can therefore record the whole response, from the first day to the deadline and the weeks after it.

The form of our tracker follows two public pages for other transitions of the Internet. SSL Pulse grades the TLS configuration of popular sites every month by a fixed standard~\cite{sslpulse}, and a page by Cloudflare lists by name the Internet providers that validate routes of the Border Gateway Protocol (BGP)~\cite{isbgpsafeyet}. Both pages name the parties that have not yet acted, which gives these parties a reason to act and gives everyone else a measure of progress. \sysname applies a fixed list, fixed grades and a record per site to the post-quantum migration. Unlike SSL Pulse, it scans every day and keeps the result of each site, so a change at one site appears on the next day instead of in the next monthly report. Because readers quote these counts, \sysname also publishes how it checks them. Every change of its method has a version and a date, and the comparison with headless Chrome is repeated every week on a new sample (\S\ref{sec:impl}).

\section{Discussion}
\label{sec:discussion}

\rih{Remedies for Affected Sites.} A site is affected because of a key that its CA holds, so the remedy is a certificate from a different chain. The site can keep its own key, since the rule does not cover the key in the site's certificate. The change does not interrupt the site, because the old certificate stays valid until the server switches to the new one. Two kinds of chains pass the rule today. A chain whose CA certificates all carry RSA keys is not affected, and neither is an ECDSA chain whose intermediate and root use the P-384 curve, as the ECDSA intermediates of Let's Encrypt do~\cite{le2026algorithms}. Neither change requires new software on the server, because browsers have verified RSA and P-384 signatures for many years.

The party that has to act is the one that manages the certificate. A site that requests its own certificates can choose such a chain at the next renewal. For a site behind a CDN or a hosting company, the provider obtains the certificate, so the change is on the provider's side or in the certificate settings of the site's plan. The bare domain and the www name of a site can have different providers, and such a site can be affected under one of the two names only, so the lookup reports the chain of each name. Most affected sites will receive a new certificate before the deadline in any case, because \ExpBeforeN of the \AffectedN affected sites hold a certificate that expires before 15 March (Section~\ref{sec:results}). The new certificate passes the rule only if an intermediate without a P-256 key signs it. The lookup of \sysname names the CA key that triggers the rule for a site, and the daily record shows on the next day whether a renewal moved the site to a chain that passes.

An owner can also check a chain without the tracker. The page shows the OpenSSL command that prints the key of every certificate a server sends, and a CA certificate whose key appears as prime256v1 triggers the rule. The same page explains that a hybrid key exchange needs only TLS 1.3 and a library with ML-KEM, such as OpenSSL 3.5, and no new certificate, so a site can close the first exposure with a software update.

\rih{Use Beyond the Deadline.} The tracker is not tied to this one date. After 15 March, the same record will show which sites still served an affected chain on the day the rule took effect and how long they needed to recover, a measurement that studies of earlier events could begin only after the event. The record will also show the first post-quantum certificates on live sites, since the scanner already reports the algorithm of every key on the chain. In addition, the design carries over to later rules. A browser rule that names another key type, such as RSA keys below a given size, needs only a different mark on the chain that the tracker already builds, and the list, the handshake and the daily record stay as they are. Other groups can therefore build the same tracker for other lists of sites, for example the sites of one country or one sector, and compare their results with ours through the method versions that we publish.

\rih{Limitations.} \sysname measures the two most common names of each site, the bare domain and the www name, so other subdomains and services other than the Web are outside its record. It counts sites, so a share in this paper is not a share of traffic or of users. The scanner connects over IPv4 from networks in the United States, and a site that answers differently over IPv6 or in another region may differ from our record. For a site behind a CDN, the handshake ends at the CDN, and the connection from the CDN to the site's own server is not visible. The scanner builds each chain to the roots that Mozilla trusts, while Chrome uses its own root store. However, on \ScanDay every affected chain ended at a root that is also in Chrome's store. Finally, the record under the current method covers \TrackDays days, so it gives the starting point of the response and not yet its pace.

\section{Conclusion}
\label{sec:conclusion}

Websites depend on classical public-key cryptography for confidentiality and for authentication, and each use has an attacker. Traffic can be recorded today and decrypted later with a powerful quantum computer, and one broken CA key lets an attacker impersonate any site. After reports of AI-assisted advances in cryptanalysis and warnings from the NSA, Chrome, Edge and Safari will distrust every certificate chain with a P-256 CA key from 15 March 2027. However, public post-quantum trackers follow the key exchange only, and on-demand checkers test one site at a time. We presented \sysname, the first academic web tracker of both exposures, which tests the same \PanelSites websites under two names every day, builds each chain as a browser does, and was validated against headless Chrome. On \ScanDay, \ClassicalPct of reachable sites still used a classical key exchange and no site served a post-quantum certificate, while \AffectedN sites, one in four, chained to a P-256 CA key, a number that fell by only \NetDropN in the first week. Site owners can look up their site today, and CAs and browser vendors can see how many sites remain exposed until the deadline.

\section*{Ethics}

The tracker collects only what a web server sends to every client that connects to it, namely the handshake parameters and the certificates. In the normal case it makes one TLS handshake per name per day and at most one request for the home page, so the load on a site is below that of a single page visit. The study involves no human subjects and no personal data. The public page names sites together with their results. We consider this appropriate, because the result of a site is visible to anyone who connects to it and the CA certificates with P-256 keys are public, so the page reveals nothing that a single connection to a site would not show. For an affected site, the result means that browsers will show a warning from a known date. Publishing the list before that date gives site owners, CAs and hosting companies time to act, which is the purpose of the tracker.

\bibliographystyle{plain}
\bibliography{refs}

\end{document}